\pdfoutput=1
\documentclass[journal]{IEEEtran}
\usepackage{amsmath,amssymb}
\usepackage{graphicx}
\usepackage{booktabs}
\usepackage{array}

\newtheorem{lemma}{Lemma}
\newtheorem{proposition}{Proposition}

\begin{document}

\title{Resolution Is Not Accuracy in\\Direct-Bit-Controlled CORDIC Rotators}

\author{Mohd~Tasleem~Khan,~\IEEEmembership{Senior~Member,~IEEE}%
\thanks{M. T. Khan is with the School of Engineering and Physical Sciences, Heriot-Watt University, Edinburgh EH14 4AS, U.K. (e-mail: M.T.Khan@hw.ac.uk).}\thanks{This work has been submitted to the IEEE for possible publication. Copyright may be transferred without notice, after which this version may no longer be accessible.}}

\maketitle

\begin{abstract}
Pipelined CORDIC rotators that read the micro-rotation directions directly from the bits of the rotation angle have recently reached the lowest adder counts reported for this class of circuits. Their precision is usually quoted as the resolution, that is, the angle left after the last stage. This brief shows that resolution and accuracy are not the same for these rotators. Since the directions are fixed before any rotation takes place, the small angle and magnitude errors of the shift-and-add coefficients are never corrected and they add up along the pipeline. A bound on the resulting error is derived and shown to be attained. For the uniformly distributed (UD) CORDIC, the worst-case error is more than five times the stated resolution. Two low-cost corrections are then proposed. The first cancels the accumulated angle error in the final nano-rotation by means of a small table and one subtractor. The second equalizes the magnitudes of the coefficients that share a stage by adding one shifted term. In a 16-bit FPGA implementation, the first correction reduces the worst-case error of the binary UD rotator from $0.155^\circ$ to $0.033^\circ$ for less than 1\,\% more look-up tables.
\end{abstract}


\section{Introduction}
\IEEEPARstart{P}{lane} rotation is a basic operation in many signal processing systems. It applies the twiddle factors of the fast Fourier transform (FFT) \cite{garrido22}, carries out the Givens rotations of QR-decomposition-based adaptive filters \cite{lightbody03}, converts between Cartesian and polar coordinates in synchronizers and frequency estimators \cite{meher09}, and appears in graphics processors \cite{lang05} and in function evaluation on FPGAs \cite{paz23}. A rotation can be computed with a complex multiplier and a table of sines and cosines, but this needs four real multipliers and a table that grows with the angular resolution. The coordinate rotation digital computer (CORDIC) \cite{volder59} avoids both. It splits the rotation into a sequence of micro-rotations by fixed angles, each computed with shifts and additions only, which makes it attractive for ASICs and for FPGA designs in which multipliers are scarce or reserved for other tasks \cite{andraka98,meher09}.

The price is that each micro-rotation adds roughly one bit of angular resolution, so CORDIC pipelines are long. Much of the work on CORDIC has therefore aimed at fewer or cheaper stages, for instance through angle recoding \cite{hu93}, scaling-free stages based on Taylor approximations \cite{jaime10,aggarwal12}, and new sets of micro-rotation angles \cite{garrido16,changela21,changela23,verma25}; surveys are available in \cite{andraka98,meher09,changela23s}. Another line of work simplifies the control of the rotator, i.e., the logic that decides the direction of each micro-rotation. The conventional CORDIC tracks the remaining angle, at the cost of one adder per stage. The directions can instead be stored in a memory \cite{chang03} or read directly from the bits of the input angle, which removes the angle datapath. Direct-bit control relies on consecutive micro-rotation angles that differ by a factor of two, which holds approximately for the conventional angles \cite{garrido07,banerjee01} and exactly for the angles $2^{-i}$\,rad \cite{wadkar19,wang21,garrido25}. The uniformly distributed (UD) CORDIC \cite{garrido25} combines direct-bit control with optimized shift-and-add stages and is reported to need the fewest adders among pipelined CORDIC rotators for a given resolution.

\begin{figure}[t]
\centering
\includegraphics[width=\columnwidth]{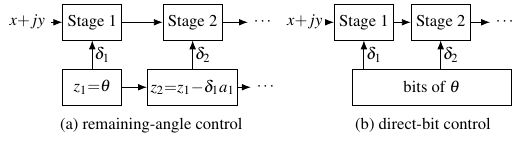}
\caption{Control of a CORDIC rotator. (a) The remaining angle is tracked with the actual stage angles $a_i$. (b) The directions are read from the bits of the input angle and the stage angles are never observed.}
\label{fig:ctrl}
\end{figure}

These rotators are compared by their resolution, defined in \cite{garrido25} as the range of the angle left after the last stage, together with the accuracy of each stage evaluated on its own \cite{garrido14,garrido25}; the end-to-end error of the rotator is not reported. In \cite{garrido25}, the stage angles approximate $2^{-i}$ with high accuracy, so that consecutive angles are almost in a ratio of two. Resolution is a fair measure when the directions follow the remaining angle, as in the conventional CORDIC, CORDIC~II \cite{garrido16} and the rotator in \cite{verma25}, because an error made in one stage is seen and corrected by the following ones. The classical error analyses of CORDIC \cite{hu92,kota93} consider this control, for which the angle approximation error is bounded by the smallest micro-rotation angle. With direct-bit control the property is lost, as Fig.~\ref{fig:ctrl} illustrates. The directions are fixed by the bits of the input angle before any rotation is made, so the difference between the angle that a shift-and-add coefficient actually rotates and the angle it stands for is never observed, and these differences add up along the pipeline. When a stage selects among several coefficients, their magnitudes also differ slightly, which appears as a gain error that depends on the input angle. To the author's knowledge, the end-to-end accuracy of direct-bit-controlled rotators has not been analyzed.

This brief makes three contributions. First, it derives bounds on the end-to-end error of direct-bit-controlled rotators and shows that, for the binary UD CORDIC, the bound is attained and is more than five times the stated resolution. Second, it proposes two corrections: a mismatch-absorbing nano-rotation, which cancels the accumulated angle error with a small table and one subtractor, and a magnitude-equalized micro-rotation, which removes the gain variation of multi-angle stages with one shifted term. Third, it implements the first correction in 16-bit hardware on a Xilinx 7-series FPGA and compares it against the UD CORDIC of \cite{garrido25} and a conventional CORDIC of the same resolution.

The remainder of this brief is organized as follows. Section~II states the problem, Section~III derives the error bounds, Section~IV presents the corrections, Section~V reports and discusses the results, and Section~VI concludes the brief.

\section{Direct-Bit Control and the Accuracy Problem}
\subsection{Rotation Error}
A rotator computes $X+jY=(x+jy)\,e^{j\theta}$. A CORDIC-type rotator realizes $e^{j\theta}$ as a product of coefficients $P_i=C_i+jS_i$ with small integer parts, so that each stage needs only shifts and additions. Coefficient $P_i$ rotates by $a_i=\arctan(S_i/C_i)$ and scales by $|P_i|$. The overall scaling $R$ is a constant that is compensated once at the output, or accepted. As in \cite{garrido14}, the error is measured in the complex plane,
\begin{equation}
e(\theta)=\Big|\frac{1}{R}\prod_i P_i(\theta)-e^{j\theta}\Big|,\qquad e_{\max}=\max_\theta e(\theta).
\label{eq:err}
\end{equation}
For a pure angle error $\varphi$, $e=2|\sin(\varphi/2)|\approx|\varphi|$, so $e_{\max}$ in radians can be compared directly with the resolution. Both are given in degrees in the numerical results.

\subsection{Two Ways of Controlling the Stages}
The two kinds of control are contrasted in Fig.~\ref{fig:ctrl}. In the conventional CORDIC, shown in Fig.~\ref{fig:ctrl}(a), the remaining angle is updated as $z_{i+1}=z_i-\delta_i a_i$ and the direction $\delta_i\in\{-1,1\}$ follows its sign. Since $z$ is updated with the angle that the stage really rotates, an error made in one stage is seen by the next one.

In direct-bit control, shown in Fig.~\ref{fig:ctrl}(b), the nominal angles are powers of two, $\alpha_i=2^{-i}$, and the directions are derived from the bits of $\theta\in[-1,1)$. Let $u=(\theta+1)/2\in[0,1)$, which in two's complement is obtained by inverting the sign bit of $\theta$, and let $c_1,c_2,\dots$ be the bits of $u$, so that $u=\sum_{i=1}^{N}c_i2^{-i}+u_N$ with $0\le u_N<2^{-N}$. Since $\sum_{i=1}^{N}2^{-i}=1-2^{-N}$, setting $\delta_i=2c_i-1$ gives
\begin{equation}
\theta=\sum_{i=1}^{N}\delta_i\,\alpha_i+r,\qquad r=2u_N-2^{-N}\in[-2^{-N},2^{-N}).
\label{eq:dec}
\end{equation}
The $N$ directions are thus the bits of $u$, and the remainder $r$ is formed by the bits below them. A stage, however, rotates by $a_i=\alpha_i+\epsilon_i$, where $\epsilon_i$ is the mismatch of its coefficient. As the $\delta_i$ do not depend on $a_i$, the mismatches are never compensated.

\subsection{Binary UD CORDIC}
In the binary UD CORDIC \cite{garrido25}, a trivial rotation by a multiple of $90^\circ$ leaves an angle in $[-1,1)$\,rad, which is still denoted by $\theta$. Seven micro-rotation stages follow ($N=7$), with coefficients $64+j35$, $63+j16$ and $127+j16$ for the first three stages and $2^i+j$ for stages 4 to 7. The negative rotation of a stage is obtained by swapping the real and imaginary parts at its input and output, so every stage has a constant gain. A final nano-rotation \cite{garrido16} by $C+jk$, with $C=1024$ and $k=\mathrm{round}(C r)\in\{-8,\dots,8\}$, removes the remainder in \eqref{eq:dec} and sets the resolution to $\pm1/(2C)$\,rad, i.e., $\pm0.028^\circ$. Table~\ref{tab:eps} lists the mismatches $\epsilon_i$. Each stage on its own has an effective word length \cite{garrido14} above 11 bits.

\begin{table}[t]
\caption{Angle Mismatch of the Binary UD CORDIC Stages \cite{garrido25}}
\label{tab:eps}
\centering\footnotesize
\setlength{\tabcolsep}{3.6pt}
\begin{tabular}{@{}lccccccc@{}}
\toprule
Stage $i$ & 1 & 2 & 3 & 4 & 5 & 6 & 7\\
\midrule
$\epsilon_i$ ($10^{-4}$ rad) & $4.41$ & $-12.90$ & $3.24$ & $-0.81$ & $-0.10$ & $-0.013$ & $-0.0016$\\
\bottomrule
\end{tabular}
\end{table}

\section{Error Analysis}
The error of a pipeline of stages is bounded by the following property of products.

\begin{lemma}\label{lem:prod}
Let $u_1,\dots,u_n$ and $v_1,\dots,v_n$ be complex numbers with $|u_s|,|v_s|\le1+\gamma$. Then
\begin{equation}
\Big|\prod_{s=1}^{n}u_s-\prod_{s=1}^{n}v_s\Big|\le(1+\gamma)^{n-1}\sum_{s=1}^{n}|u_s-v_s|.
\label{eq:lemma}
\end{equation}
\end{lemma}
\begin{IEEEproof}
The difference of the products telescopes into $\sum_s\big(\prod_{t<s}v_t\big)(u_s-v_s)\big(\prod_{t>s}u_t\big)$, and each term is bounded by $(1+\gamma)^{n-1}|u_s-v_s|$.
\end{IEEEproof}

In \eqref{eq:err}, $u_s$ is the normalized coefficient used by stage $s$ and $v_s$ the ideal unit rotation by its nominal angle. The lemma states that, without feedback from the actual stage angles, the stage errors can at most add up. The next two subsections show when they actually do.

\subsection{Constant-Gain Stages}
\begin{proposition}\label{prop:bin}
Consider a rotator with constant-gain stages controlled as in \eqref{eq:dec} and a nano-rotation by $C+jk$ with $k=\mathrm{round}(Cr)$. Then
\begin{equation}
e_{\max}\le\sum_{i=1}^{N}|\epsilon_i|+\frac{1}{2C}+\eta,
\label{eq:bound}
\end{equation}
where $\eta\le k_{\max}^3/(3C^3)+k_{\max}^2/(2C^2)$ accounts for the nonlinearity and gain variation of the nano-rotation. The first term is attained.
\end{proposition}
\begin{IEEEproof}
With constant gain, stage $i$ multiplies by $e^{j\delta_ia_i}$, and $|e^{j\delta_ia_i}-e^{j\delta_i\alpha_i}|=2|\sin(\epsilon_i/2)|\le|\epsilon_i|$. Lemma~\ref{lem:prod} with $\gamma=0$ gives the first term. The nano-rotation rotates by $\arctan(k/C)$ instead of $r$; rounding $k$ contributes at most $1/(2C)$, the deviation of $\arctan(k/C)$ from $k/C$ at most $k_{\max}^3/(3C^3)$, and the gain of $C+jk$ varies by at most $k_{\max}^2/(2C^2)$. Apart from this gain variation, all errors are rotations and add as angles. Every pattern of directions occurs for some $\theta$, including $\delta_i=\mathrm{sign}(\epsilon_i)$, and for it the angle errors $\delta_i\epsilon_i$ all have the same sign, so the first term is reached.
\end{IEEEproof}

\begin{figure}[t]
\centering
\includegraphics{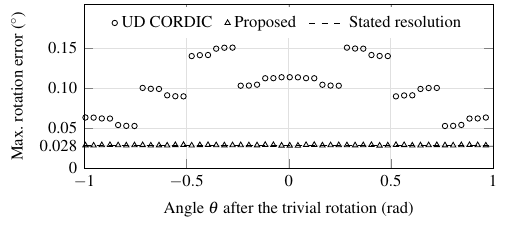}
\caption{Largest rotation error in each of 50 intervals of the angle $\theta$ after the trivial rotation for the binary UD CORDIC \cite{garrido25} and for the proposed rotator with the mismatch-absorbing nano-rotation ($K=4$). The dashed line marks the stated resolution of $0.028^\circ$.}
\label{fig:env}
\end{figure}

For the binary UD CORDIC, $\sum_i|\epsilon_i|=2.15\times10^{-3}$\,rad and $1/(2C)=4.9\times10^{-4}$\,rad, so the first two terms of \eqref{eq:bound} amount to $0.151^\circ$ against a stated resolution of $\pm0.028^\circ$, while $\eta<5\times10^{-5}$\,rad is small. Fig.~\ref{fig:env} shows the largest error over the input range, obtained by evaluating \eqref{eq:err} with the coefficients of \cite{garrido25} at $2^{20}+1$ angles. The bound is reached up to $\eta$, and the error follows the sign pattern of $\epsilon_1$, $\epsilon_2$ and $\epsilon_3$. Most of the error therefore comes from the first three stages, whose coefficients are the ones designed specifically for the UD angle set.

\subsection{Multi-Angle Stages}
The CSD UD CORDIC \cite{garrido25} converts the input angle to canonical signed digits (CSD) and merges two consecutive stages into one that rotates by $0$, $\pm\alpha$ or $\pm2\alpha$, which halves the number of stages. Stage $s$ selects among three coefficients $P_{s,0},P_{s,1},P_{s,2}$ and their conjugates, normalized by a common scaling $R_s$, which is chosen here to minimize the stage error. Because these coefficients have different magnitudes, the stages no longer have constant gain. Applying Lemma~\ref{lem:prod} with $u_s=P_{s,k}/R_s$ and $v_s=e^{j\alpha_{s,k}}$ gives
\begin{equation}
e_{\max}\le(1+\gamma)^{n-1}\sum_{s=1}^{n}\mu_s+e_{\mathrm{q}},\qquad \mu_s=\max_k\Big|\frac{P_{s,k}}{R_s}-e^{j\alpha_{s,k}}\Big|,
\label{eq:boundcsd}
\end{equation}
where $\mu_s$ is the rotation error of stage $s$ in the sense of \cite{garrido14}, $\gamma\le\max_s\mu_s$ is negligible, and $e_{\mathrm{q}}$ is the quantization of the input angle. Unlike \eqref{eq:bound}, this bound need not be attained, because the CSD digits cannot take every combination of values.

From the third stage on, stage $s$ uses $P_{s,k}=2^m+jk$ with $m=2s-1$ and $k\in\{0,1,2\}$. Since $|2^m+jk|^2=4^m+k^2$, the relative gain spread of the stage is
\begin{equation}
\rho_s=\frac{|2^m+j2|}{2^m}-1\approx2^{1-2m}.
\label{eq:rho}
\end{equation}
For $s=3$, $\rho_3=1.95\times10^{-3}$ and $\mu_3=9.8\times10^{-4}$, which is larger than the rotation errors of the first two stages, $5.3\times10^{-4}$ and $6.5\times10^{-4}$. The sum in \eqref{eq:boundcsd} is $0.127^\circ$, and the evaluated error is $0.089^\circ$ for all three variants of \cite{garrido25}, above their stated resolutions of $\pm0.056^\circ$, $\pm0.014^\circ$ and $\pm0.0035^\circ$.

\section{Proposed Corrections}
\subsection{Mismatch-Absorbing Nano-Rotation}
The angle error accumulated by the first $K$ stages, $c=\sum_{i\le K}\delta_i\epsilon_i$, depends only on the first $K$ directions. It can therefore be stored in a table of $2^K$ words and removed from the remainder before the nano-rotation index is formed,
\begin{equation}
k=\mathrm{round}\big(C\,(r-\hat c)\big),
\label{eq:kcomp}
\end{equation}
where $\hat c$ is the table output. The nano-rotation then rotates by $r-\hat c$ up to its own rounding, and the first $K$ mismatches cancel. Repeating the proof of Proposition~\ref{prop:bin} gives
\begin{equation}
e_{\max}\le\sum_{i=K+1}^{N}|\epsilon_i|+\frac{1}{2C}+|c-\hat c|+\eta,
\label{eq:boundK}
\end{equation}
where $|c-\hat c|$ is the rounding error of the table. With $\hat c$ stored in units of $2^{-16}$\,rad it is below $8\times10^{-6}$\,rad. The correction also widens the range of $k$. From \eqref{eq:dec} and \eqref{eq:kcomp}, $|k|\le\lceil C(2^{-N}+\sum_{i\le K}|\epsilon_i|)\rceil=11$ for $K=4$; over all input angles, $|k|\le10$. Like the values $|k|\le8$ of \cite{garrido25}, every $|k|\le10$ is the sum of at most two signed powers of two, so the nano-rotation needs no extra adders; only its multiplexers grow.

Table~\ref{tab:K} lists the first term of \eqref{eq:boundK}, the bound and the evaluated error as functions of $K$. Since $|\epsilon_i|$ falls quickly after the third stage, four stages are enough: for $K=4$ the remaining mismatch is $1.2\times10^{-5}$\,rad and the error, $0.029^\circ$, is set by the nano-rotation step $1/(2C)$. A 16-word table is therefore used.

\begin{table}[t]
\caption{Effect of the Number of Compensated Stages $K$}
\label{tab:K}
\centering\footnotesize
\setlength{\tabcolsep}{4pt}
\begin{tabular}{@{}lcccccc@{}}
\toprule
$K$ & 0 & 1 & 2 & 3 & 4 & 5\\
\midrule
$\sum_{i>K}|\epsilon_i|$ ($10^{-4}$ rad) & 21.5 & 17.1 & 4.17 & 0.93 & 0.12 & 0.01\\
Bound \eqref{eq:boundK} ($^\circ$) & 0.153 & 0.128 & 0.055 & 0.037 & 0.032 & 0.032\\
Evaluated $e_{\max}$ ($^\circ$) & 0.151 & 0.126 & 0.052 & 0.034 & 0.029 & 0.028\\
\bottomrule
\end{tabular}
\end{table}

\begin{figure}[t]
\centering
\includegraphics{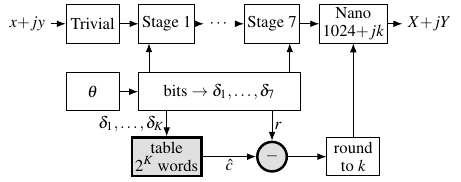}
\caption{Binary UD CORDIC with the mismatch-absorbing nano-rotation. The shaded blocks are added to the design of \cite{garrido25}.}
\label{fig:arch}
\end{figure}

Fig.~\ref{fig:arch} shows the resulting rotator. The micro-rotation stages are not modified; the control gains the table and one subtractor. Since $k$ is needed only at the last stage, both can be placed one pipeline stage after the input, in parallel with the first micro-rotation, so they do not lie on the critical path.

\subsection{Magnitude-Equalized Micro-Rotation}
The spread in \eqref{eq:rho} comes from the term $k^2$ in $|2^m+jk|^2$. A unit rotation by $k/2^m$ has the real part $\cos(k/2^m)\approx1-k^2/2^{2m+1}$, which suggests lowering the real part of the coefficient by the same second-order term:
\begin{equation}
P_k=\Big(2^m-\frac{k^2}{2^{m+1}}\Big)+jk,\qquad |P_k|^2=4^m+\frac{k^4}{4^{m+1}}.
\label{eq:comp}
\end{equation}
The term $k^2$ cancels, and the relative spread drops from about $k^2/2^{2m+1}$ to $k^4/2^{4m+3}$, i.e., from $1.95\times10^{-3}$ to $1.9\times10^{-6}$ for $s=3$. Expanding the angle of $P_k$,
\begin{equation}
\arctan\frac{k}{2^m-k^2/2^{m+1}}=\frac{k}{2^m}+\frac{k^3}{6\cdot8^m}+O\Big(\frac{k^5}{32^m}\Big),
\label{eq:angcomp}
\end{equation}
whereas $\arctan(k/2^m)=k/2^m-k^3/(3\cdot8^m)+O(k^5/32^m)$. The angle mismatch is thus halved as well. As a result, $\mu_3$ falls from $9.8\times10^{-4}$ to $4.1\times10^{-5}$ and $\mu_4$ from $6.1\times10^{-5}$ to $6.4\times10^{-7}$.

\begin{figure}[t]
\centering
\includegraphics{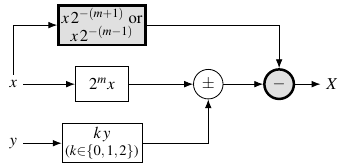}
\caption{Real part of a CSD UD stage $s\ge3$ with the magnitude equalization of \eqref{eq:comp}; the imaginary part is built in the same way. The shaded blocks are added.}
\label{fig:stage}
\end{figure}

For $k=1$ and $k=2$ the added term is $x\,2^{-(m+1)}$ or $x\,2^{-(m-1)}$. It is a choice between two hard-wired shifts, made by the same control signals as the stage, followed by one subtraction, as shown in Fig.~\ref{fig:stage}. Each equalized stage thus costs one adder per output. Since $\rho_s$ decreases by a factor of 16 per stage, only the first one or two stages of the form $2^m+jk$ need it: stage 3 for the six- and seven-stage variants, and stages 3 and 4 for the eight-stage variant.

\subsection{Coefficients of the First Two CSD Stages}
After equalization, the first two stages dominate \eqref{eq:boundcsd}. They rotate by $\{0,0.5,1\}$ and $\{0,2^{-3},2^{-2}\}$\,rad, for which no small integer coefficients have exact angles and equal magnitudes at the same time. They are selected by trying integer scalings $R$, rounding $R\,e^{j\alpha}$ for each angle, and keeping the set with the fewest nonzero CSD digits whose error $\mu_s$ stays below a target. With a target of $10^{-3}$ this search returns exactly the coefficients of \cite{garrido25}. Within this search, they are the coefficients with the fewest nonzero digits for a per-stage error of $10^{-3}$, whereas an end-to-end error below the stated resolution needs tighter targets, which give the sets in Table~\ref{tab:sets}.

\begin{table}[t]
\caption{Coefficients of the First Two CSD UD Stages}
\label{tab:sets}
\centering\footnotesize
\setlength{\tabcolsep}{2.6pt}
\begin{tabular}{@{}llcc@{}}
\toprule
Set & Stage 1 / Stage 2 coefficients & $\mu_s$ & Digits\\
\midrule
\cite{garrido25} & $296$, $260{+}j142$, $160{+}j249$ & $5.3{\times}10^{-4}$ & 13\\
 & $129$, $128{+}j16$, $125{+}j32$ & $6.5{\times}10^{-4}$ & 8\\
A & $1022$, $897{+}j490$, $552{+}j860$ & $1.7{\times}10^{-4}$ & 16\\
 & $2048$, $2032{+}j255$, $1984{+}j507$ & $1.9{\times}10^{-4}$ & 10\\
B & $8528$, $7484{+}j4089$, $4608{+}j7176$ & $4.9{\times}10^{-5}$ & 17\\
 & $8192$, $8128{+}j1021$, $7937{+}j2027$ & $4.2{\times}10^{-5}$ & 13\\
C & $10496$, $9211{+}j5032$, $5671{+}j8832$ & $5.6{\times}10^{-6}$ & 21\\
 & $6144$, $6096{+}j766$, $5953{+}j1520$ & $8.0{\times}10^{-6}$ & 17\\
\bottomrule
\end{tabular}
\end{table}

\section{Results and Discussion}
The binary UD CORDIC of \cite{garrido25}, the same rotator with the mismatch-absorbing nano-rotation, and a conventional CORDIC were described in Verilog with identical interfaces: 16-bit inputs and outputs in Q2.14 format, a 16-bit Q3.13 angle in radians covering $[-\pi,\pi)$ instead of the 13-bit angle of \cite{garrido25}, the same trivial rotation, which leaves an angle in $[-\pi/4,\pi/4]$, a 20-bit internal datapath and rounding after every stage. The conventional CORDIC uses twelve micro-rotations, which gives the same resolution of $\pm0.028^\circ$. The outputs of the three designs were verified in simulation against a fixed-point model of each design. The accuracy was measured on $4\times10^5$ random inputs with magnitudes between 0.5 and 1, after removing the constant gain of each design. An exhaustive check over all 51\,472 input angles, each with eight random inputs, changes the worst-case errors by at most $0.001^\circ$ and the RMS errors not at all.

The designs were placed and routed out of context with Vivado 2022.2 on a Kintex-7 XC7K160T-1 device with a clock target of 2.5\,ns, and the maximum frequency was estimated from the worst setup slack. DSP blocks were disabled, so that all the arithmetic, including the multiplications by constant coefficients, is implemented in look-up tables (LUTs). The dynamic power was estimated on the routed designs at 100\,MHz, without simulation activity and with the inputs toggling at 50\,\%. The UD CORDIC was re-implemented, and the values should not be compared with those of \cite{garrido25} for a Virtex-7 device, as figures from different devices and tools are not directly comparable.

The results are listed in Table~\ref{tab:fpga}. The worst-case error of the binary UD CORDIC of \cite{garrido25} is $0.155^\circ$, slightly above the value of Section~III because it includes the rounding of the 16-bit datapath. The error is a property of direct-bit control rather than of the stage design of \cite{garrido25}, whose stages individually meet their targeted accuracy. The proposed rotator reduces the worst-case error to $0.033^\circ$ and the RMS error from $0.091^\circ$ to $0.016^\circ$, which is close to the accuracy of the conventional CORDIC. The cost is 7 LUTs ($0.9\,\%$) and 11 flip-flops ($2.7\,\%$), with the same latency. The added logic does not limit the clock frequency, since it operates in parallel with the first micro-rotation, as described in Section~IV; the small difference between the frequencies of the two UD rotators is attributed to placement and routing.

Compared with the conventional CORDIC, the proposed rotator needs 42\,\% fewer flip-flops and four fewer clock cycles, because it has fewer stages and no angle datapath. The saving in LUTs is small, 4\,\%, since the first three UD stages and the nano-rotation need more than one addition per output. For the same reason, the conventional CORDIC, with a single addition per output in each stage, reaches a higher clock frequency. The main advantage of direct-bit control in this implementation is therefore in registers and in latency in cycles, and the proposed correction preserves it.

The estimated dynamic power is 25\,mW for the proposed rotator, against 24\,mW for the UD CORDIC and 30\,mW for the conventional one. The correction thus has little effect on power. These vectorless estimates, reported in steps of 1\,mW, are indicative only.

\begin{table}[t]
\caption{16-bit Rotators on a Kintex-7 XC7K160T-1 FPGA (Post-Route, Without DSP Blocks)}
\label{tab:fpga}
\centering\footnotesize
\setlength{\tabcolsep}{2.6pt}
\begin{tabular}{@{}lccccccc@{}}
\toprule
 & & & Latency & $f_{\max}$ & Power$^{a}$ & & \\
Design & LUT & FF & (cycles) & (MHz) & (mW) & $e_{\max}$ & RMS\\
\midrule
Conventional & 836 & 711 & 14 & 421 & 30 & $0.031^\circ$ & $0.016^\circ$\\
UD \cite{garrido25} & 793 & 402 & 10 & 271 & 24 & $0.155^\circ$ & $0.091^\circ$\\
Proposed & 800 & 413 & 10 & 282 & 25 & $0.033^\circ$ & $0.016^\circ$\\
\bottomrule
\multicolumn{8}{@{}l@{}}{\footnotesize $^{a}$Estimated dynamic power at 100\,MHz.}\\
\end{tabular}
\end{table}

For the CSD variants, the error was evaluated with \eqref{eq:err} at all $2^{2n}$ values of the $2n$-bit angle that remains after the trivial rotation \cite{garrido25}, with the scaling $R$ that minimizes $e_{\max}$ for each design. The error is measured with respect to the angle represented by the input bits, i.e., without the input quantization $e_{\mathrm{q}}$. The results are listed in Table~\ref{tab:csd}. For all three original variants, the error is $0.089^\circ$. Equalizing stage~3 removes the largest term of \eqref{eq:boundcsd}, and with the coefficient sets of Table~\ref{tab:sets} the errors fall to $0.019^\circ$, $0.0078^\circ$ and $0.0028^\circ$, below the stated resolutions. The cost of the new first-stage coefficients depends on how the multipliers of \cite{garrido25} are realized, so it is given in nonzero digits.

\begin{table}[t]
\caption{CSD UD CORDIC: Stated Resolution and Evaluated Error}
\label{tab:csd}
\centering\footnotesize
\setlength{\tabcolsep}{2.2pt}
\begin{tabular}{@{}ccccccccc@{}}
\toprule
 & & \multicolumn{2}{c}{UD CORDIC \cite{garrido25}} & \multicolumn{5}{c}{Proposed}\\
\cmidrule(lr){3-4}\cmidrule(l){5-9}
$n$ & Resolution & Adders & $e_{\max}$ & Set & Eq. & +Add. & +Dig. & $e_{\max}$\\
\midrule
6 & $\pm0.056^\circ$ & 24 & $0.089^\circ$ & A & 3 & 2 & 5 & $0.019^\circ$\\
7 & $\pm0.014^\circ$ & 26 & $0.089^\circ$ & B & 3 & 2 & 9 & $0.0078^\circ$\\
8 & $\pm0.0035^\circ$ & 28 & $0.089^\circ$ & C & 3, 4 & 4 & 17 & $0.0028^\circ$\\
\bottomrule
\multicolumn{9}{@{}p{\columnwidth}@{}}{\footnotesize $n$: stages; Set: stages 1--2 from Table~\ref{tab:sets}; Eq.: equalized stages; +Add., +Dig.: extra adders and nonzero digits.}\\
\end{tabular}
\end{table}

Beyond the UD CORDIC, the analysis of Section~III holds for any rotator whose directions are fixed before the rotation, including direct-bit control with the conventional angles \cite{garrido07,banerjee01} when the directions are taken from the bits of the angle as in \eqref{eq:dec}; the mismatch of stage $i$ is then the difference between $\arctan2^{-i}$ and the binary weight of its bit. The mismatch-absorbing nano-rotation applies whenever the accumulated error depends only on the first $K$ directions. Since \eqref{eq:bound} and \eqref{eq:boundcsd} need only the coefficients, a direct-bit rotator can be checked before any simulation, and the corrected rotator keeps the interface and the latency of the original one, so it can replace it without other changes.

\section{Conclusion}
With direct-bit control, coefficient mismatches are never corrected, so resolution does not measure accuracy. The worst-case error of the binary UD CORDIC is more than five times its stated resolution, and that of the eight-stage CSD variant about 25 times. A mismatch-absorbing nano-rotation, built from a 16-word table and one subtractor, brings the binary rotator close to the accuracy of a conventional CORDIC for less than 1\,\% more LUTs, while keeping the savings of direct-bit control in registers and latency. Magnitude-equalized micro-rotations and new first-stage coefficients bring the CSD variants below their stated resolution. Future work will choose the stage coefficients and the correction table jointly for a target end-to-end error.

\end{document}